\documentclass[10pt,a4paper]{article}

\usepackage[margin=0.95in]{geometry}
\usepackage[utf8]{inputenc}
\usepackage[T1]{fontenc}
\usepackage{lmodern}
\usepackage{microtype}
\usepackage{amsmath,amssymb,amsfonts}
\usepackage{booktabs}
\usepackage{multirow}
\usepackage{graphicx}
\usepackage{xcolor}
\usepackage{enumitem}
\usepackage{caption}
\usepackage{fancyhdr}
\usepackage[colorlinks=true,linkcolor=blue!60!black,citecolor=blue!60!black,urlcolor=blue!60!black]{hyperref}

\newcommand{\R}{\mathbb{R}}
\newcommand{\PhiW}{\Phi_W}
\newcommand{\Fpp}{\mathcal{F}_{\mathrm{PP}}}
\newcommand{\Fpf}{\mathcal{F}_{\mathrm{PF}}}

\title{\textbf{On the Interaction of Tokens in a Dynamic Field}\\[0.4em]
\large Potato: A Constant-Memory Particle-Field Dual-Track Architecture\\
for Length Extrapolation, Associative Recall, and Latent Thinking}

\author{
\textbf{Yuntao Dai (NACHN)}\\
\small Independent Researcher\\
\small \texttt{daiyuntao123@163.com}\\[0.3em]
\small Code \& Checkpoints: \texttt{https://github.com/NACHN/Potato} \quad (License: MITNC-1.0)
}

\date{December 2026}

\begin{document}
\maketitle

\begin{abstract}
Standard autoregressive Transformers compute all-pairs token interactions through stacked distinct layers, imposing two structural ceilings: (i) an $O(N)$ linearly growing KV-cache that bottlenecks long-context decoding and degrades under length extrapolation, and (ii) a fixed architectural depth $L$ that caps multi-step reasoning without emitting verbose Chain-of-Thought (CoT) tokens.
Reinterpreting attention as a many-body interacting dynamical system, we introduce \textbf{Potato} (\emph{Particle-Field Dual-Track Network}, \texttt{PFD-Net v2.0})---named for its inference efficiency, requiring only $O(1)$ constant memory regardless of context length.
Inspired by Particle-Particle / Particle-Mesh (P3M) simulation in computational physics, Potato separates static token identity from evolving semantic state via a \emph{constant background invariant} $Z$, and decomposes inter-token forces into two strictly causal tracks: (1) a long-range \emph{live-weight operator potential field} $\PhiW \in \R^{H_f \times d_k \times d_v}$ updated online via a chunk-parallel Gated Delta-Rule, and (2) a translation-invariant short-range direct interaction window $\Fpp$. Both forces superpose into a single shared damped SwiGLU dynamical core iterated for $T$ latent relaxation steps.

Trained and evaluated entirely on a single consumer 8\,GB NVIDIA RTX 4060 GPU across thirteen controlled experiments spanning language modeling, exact associative recall, zero-CoT mathematical reasoning, non-solvable group algebra, and 2D spatial planning, Potato achieves a unified set of empirical results:
\begin{itemize}[leftmargin=1.4em,itemsep=2pt,topsep=2pt]
    \item \textbf{Real-World Language Modeling \& $8\times$ Extrapolation:} On FineWeb-Edu (35M parameters, identical $163.8\text{M}$ tokens, $N_{\text{train}}=512$), Potato outperforms an equal-parameter 8-layer Sliding-Window Transformer at every length ($45.12/41.59/40.32/41.87$ vs.\ $47.39/44.18/43.88/45.18$) and surpasses an 8-layer Global RoPE Llama-TF's \emph{in-distribution} best ($42.78$) at $2\times$, $4\times$, and $8\times$ context while halving decode bandwidth ($70.0$ vs.\ $136.9\text{ MB/tok}$ at $4\text{k}$). Scaling Potato-35M to $1.08\text{B}$ tokens lowers FineWeb-Edu perplexity to \textbf{$31.61 / 29.48 / 28.46 / 29.80$} across $512\to 4096$, while disabling $\PhiW$ degrades $@2048$ perplexity by \textbf{$+101.2\%$}, demonstrating super-scaling field utilization.
    \item \textbf{Exact Associative Recall \& 15.7M Four-Family LM:} On Zoology MQAR (retrieval gap $\ge 57 >$ local RF $44$), Potato's live-weight $\PhiW$ achieves \textbf{$97.5\% \to 93.7\%$} accuracy ($K=4\to 16$), outperforming Gated Linear Attention ($37.0\%\to 12.2\%$) and vector-slot fields ($25.7\%\to 10.3\%$). On TinyStories (15.7M), Potato ($T=4$) ranks \textbf{\#1 at every context length} ($7.90 / 7.59 / 7.75$) over Llama-TF, SWA-TF, and GLA.
    \item \textbf{Zero-CoT Latent Thinking Wavefront:} On controlled natural-language iGSM math word problems trained only on shallow depth $\text{op}\in[1..5]$ with zero CoT tokens, fixed 6-layer Llama-TF, SWA-TF, and GLA all collapse at $\text{op}=7$ ($20.3\%\text{--}27.1\%$), whereas autonomous Potato unlocks deeper reasoning monotonically by increasing test-time steps $T=6\to 8\to 12\to 20$ (\textbf{$57.0\%$} at $\text{op}=7$, \textbf{$41.7\%$} at $\text{op}=9$).
    \item \textbf{Real GPU Efficiency \& Cross-Domain Generality:} On RTX 4060 at $B=32, N=8192$, Potato ($T=4$) decodes \textbf{$2.9\times$ faster} with \textbf{$30.5\times$ less VRAM} ($103\text{ MB}$ vs.\ $3{,}147\text{ MB}$) than KV-cache Transformers and remains flat at $N=16{,}384$ where Transformers OOM; Potato-35M streams live chat at $94.1\text{ tok/s}$ in $85\text{ MB}$ VRAM. Beyond language, Potato extrapolates on $A_5/S_5$ group composition ($97.0\%/97.3\%$ at $4\times$ length), global state reversals ($99.8\%/95.4\%/82.9\%$), and 2D visual mazes ($9\times 9\to 17\times 17$: $89.5\%$ peak vs.\ 2D-ViT $0.0\%$).
\end{itemize}
We release all code, training scripts, and checkpoints openly under the MIT + NO CLAUDE license (MITNC-1.0) alongside a candid ledger of current training-speed bottlenecks to invite community Triton/CUDA kernels, sparse MoE dynamical cores, and larger-scale verification.
\end{abstract}

\section{Introduction}

The Transformer~\cite{vaswani2017attention} has unified modern sequence modeling, yet its core computational primitive---all-pairs softmax attention stacked across $L$ distinct layers---couples three logically distinct functions into a single rigid mechanism:
\begin{enumerate}[leftmargin=1.5em,itemsep=2pt,topsep=2pt]
    \item \textbf{Short-range syntax and local token binding}, which is fundamentally translation-invariant;
    \item \textbf{Long-range context memory}, which softmax attention implements by storing every historical key-value pair verbatim, causing $O(N)$ KV-cache memory growth and positional failure beyond $N_{\text{train}}$;
    \item \textbf{Sequential state evolution (reasoning depth)}, which is hard-wired to the static layer count $L$, forcing fixed-depth models to externalize multi-step computation into verbose Chain-of-Thought (CoT) tokens.
\end{enumerate}

Recent post-Transformer research has attacked these ceilings separately. Sub-quadratic linear attention and state-space models---such as Mamba-2~\cite{gu2024mamba2}, GLA~\cite{yang2024gla}, Gated DeltaNet~\cite{yang2025gateddeltanet}, and Titans~\cite{behrouz2024titans}---replace quadratic KV caches with $O(1)$ matrix memories, yet retain fixed stacked depth and cannot scale test-time reasoning internally. Conversely, depth-recurrent architectures---such as Universal Transformers~\cite{dehghani2019universal} and Recurrent Depth / Huginn~\cite{geiping2025recurrent}---loop shared Transformer blocks to perform latent reasoning, yet inherit quadratic attention and linear KV-cache growth.

In this work, we approach sequence modeling from a physical first principle: \emph{a sequence of tokens behaves as an interacting many-body particle system relaxing under a dynamic field.} In computational astrophysics and molecular dynamics, all-pairs $O(N^2)$ interactions are resolved without sacrificing long-range physics through the \textbf{Particle-Particle / Particle-Mesh (P3M)} method~\cite{hockney1988computer}, which splits pairwise forces into a sharp local direct interaction ($\Fpp$) and a smooth long-range macroscopic field ($\Fpf$).

Translating this physical decomposition into a strictly causal neural architecture yields \textbf{Potato} (\texttt{PFD-Net v2.0}), which unifies all three axes in one compact system:
\begin{itemize}[leftmargin=1.5em,itemsep=2pt,topsep=2pt]
    \item \textbf{Constant Background Invariant ($Z$):} Unlike standard residual streams that overwrite input embeddings across depth, Potato keeps normalized token embeddings $Z$ invariant throughout all $T$ evolution steps, acting as a fixed external potential that anchors particle identity and eliminates depth drift.
    \item \textbf{Live-Weight Operator Potential Field ($\PhiW$):} Early vector-slot mean-field prototypes ($\Phi \in \R^{M\times h_\phi}$) succeeded on global reversals and language modeling but saturated on dense associative recall. Upgrading $\Phi$ to a chunk-parallel \textbf{Gated Delta-Rule linear operator} $\PhiW \in \R^{H_f \times d_k \times d_v}$ enables exact online write-and-erase memory in $O(1)$ decode state.
    \item \textbf{Shared Damped Integrator with Test-Time Depth Scaling:} A single shared SwiGLU core integrates the superposed local ($\Fpp$), field ($\Fpf$), and invariant ($Z$) forces over $T$ steps. Because the weights are shared, increasing $T$ at test time extends effective reasoning depth without adding parameters or output tokens.
\end{itemize}

All design iterations, falsification experiments, baseline comparisons, and a 35M-parameter real-world English LLM trained up to $1.08\text{B}$ tokens were executed on a \textbf{single 8\,GB NVIDIA RTX 4060 GPU}. We name the architecture \textbf{Potato} to reflect our guiding goal: building a next-generation dynamic-field backbone that runs comfortably even on modest consumer hardware.

\section{The Potato Architecture}

Let $s = (s_1, \dots, s_N)$ be an input token sequence of length $N$ padded on the right to a multiple of chunk size $C$, yielding $K = N/C$ chunks.

\subsection{Constant Background Invariant and State Initialization}
Each token $s_i$ is embedded into an invariant background coordinate $z_i = \mathrm{RMSNorm}(E_{\text{emb}}[s_i]) \in \R^{d_{\text{inv}}}$. Throughout all evolution steps $t = 0, \dots, T-1$, $Z = [z_1,\dots,z_N]$ remains strictly constant. Dynamic particle states $X^{(t)} \in \R^{N \times h}$ and a static driving force are initialized linearly from $Z$:
\begin{equation}
X^{(0)} = Z W_{\text{init}}, \qquad F_Z = Z W_z, \qquad W_{\text{init}}, W_z \in \R^{d_{\text{inv}} \times h}.
\end{equation}
At every step $t$, we construct a \emph{per-stream normalized} joint particle representation
\begin{equation}
U^{(t)} = \big[\,\mathrm{RMSNorm}_X(X^{(t)}) \;\|\; Z\,\big] \in \R^{N \times (h + d_{\text{inv}})}.
\end{equation}
Empirically, applying separate RMSNorm to $X^{(t)}$ and $Z$ prior to concatenation is critical: without it, the dynamic state norm grows up to $21.1\times$ larger than $\|Z\|$, drowning out the invariant anchor and causing catastrophic entity drift.

\subsection{Track 1: Strictly Causal Live-Weight Operator Potential Field (\texorpdfstring{$\PhiW$}{Phi\_W})}
To achieve $O(N)$ parallel training and $O(1)$ constant-memory decoding without suffering the additive superposition interference of standard linear attention, Track~1 maintains a multi-head fast-weight operator matrix $\PhiW \in \R^{H_f \times d_k \times d_v}$ initialized from a learned baseline $\Phi_{\text{base}}$. For chunk $c \in \{0,\dots,K-1\}$ with normalized inputs $H_c = \mathrm{RMSNorm}_{\text{op}}(U^{(t)}_c) \in \R^{C \times (h+d_{\text{inv}})}$, we project queries, keys, values, write strengths, and retention gates per head $h \in \{1,\dots,H_f\}$:
\begin{align}
Q_c &= \mathrm{L2Norm}(H_c W_q), \quad K_c = \mathrm{L2Norm}(H_c W_k), \quad V_c = H_c W_v, \\
\beta_c &= \sigma(H_c w_\beta) \in (0,1)^C, \qquad \alpha_c = \frac{1}{C}\sum_{j=1}^C \sigma(H_{c,j} w_\alpha) \in (0,1),
\end{align}
where $\beta_c$ is self-normalized across the chunk via $\tilde{\beta}_c = \beta_c / \big(1 + \frac{4}{d_k}\sum_{j=1}^C \beta_{c,j}\big)$ to guarantee spectral stability in float32. Crucially, to preserve \emph{exact zero-leakage causality} within chunk $c$, all tokens in chunk $c$ read strictly from the \emph{prior} field state $\PhiW^{(c)}$ before $\PhiW$ is updated by chunk $c$ via the Gated Delta-Rule~\cite{schlag2021linear,yang2025gateddeltanet}:
\begin{align}
\text{\textbf{Read (Causal):}} \quad O_c &= Q_c \PhiW^{(c)} \in \R^{C \times d_v}, \\
\text{\textbf{Erase \& Write:}} \quad \tilde{\Phi}_W &= \alpha_c \PhiW^{(c)}, \qquad \PhiW^{(c+1)} = \tilde{\Phi}_W + (\tilde{\beta}_c \odot K_c)^\top \big(V_c - K_c \tilde{\Phi}_W\big).
\end{align}
Notice the error-correcting residual $(V_c - K_c \tilde{\Phi}_W)$: if key $k$ already maps to an outdated value in $\tilde{\Phi}_W$, the Delta-Rule explicitly erases the stale prediction before writing $v$. Head outputs are RMS-normalized and projected via $W_o^{\text{op}}$ to produce the long-range particle-field force $\Fpf^{(t)} \in \R^{N\times h}$. Because intra-chunk interactions occur through Track~2 (requiring $W \ge C$), zero future information can ever leak from position $j > i$ to position $i$; unit tests across every Potato variant confirm maximum future-perturbation leakage $\max|\Delta \text{logits}| = \mathbf{0.0}$.

\subsection{Track 2: Translation-Invariant Local Direct Force (\texorpdfstring{$\Fpp$}{F\_PP})}
Track~2 resolves sharp local syntax and intra-chunk dependencies via strictly causal sliding-window multi-head attention of window $W \ge C$ with Rotary Position Embeddings (RoPE):
\begin{equation}
\Fpp^{(t)} = \mathrm{CausalSWA}_W\big(Q(U^{(t)}),\, K(U^{(t)}),\, V(X^{(t)})\big).
\end{equation}
Because queries and keys attend only within relative offsets $0 \le i - j < W$, $\Fpp$ is completely invariant to sequence length $N$ and uses an $O(W)$ rolling ring buffer at decode time.

\subsection{Force Superposition, Damped Integrator, and Readout}
Track~1, Track~2, and the invariant anchor $F_Z$ combine via force superposition into a shared damped SwiGLU corrector:
\begin{align}
X_{\text{mid}}^{(t)} &= X^{(t)} + g_{\text{pf}}^{(t)} \odot \Fpf^{(t)} + g_{\text{pp}}^{(t)} \odot \Fpp^{(t)} + g_{z}^{(t)} \odot F_Z, \\
\tilde{H}^{(t)} &= \mathrm{RMSNorm}_{\text{mid}}\!\big(X_{\text{mid}}^{(t)}\big) \odot (1 + \gamma^{(t)}) + \beta^{(t)}, \\
\lambda^{(t)} &= \sigma\!\big([\tilde{H}^{(t)} \,\|\, Z]\, W_\lambda + b_\lambda\big), \\
X^{(t+1)} &= (1 - \lambda^{(t)}) \odot X_{\text{mid}}^{(t)} + \mathrm{SwiGLU}\!\big(\tilde{H}^{(t)}\big).
\end{align}
We support two time-modulation regimes:
\begin{itemize}[leftmargin=1.5em,itemsep=2pt,topsep=2pt]
    \item \textbf{Continuous Step-AdaLN (Language Modeling):} $(\gamma^{(t)}, \beta^{(t)}, g_{\text{pf}}^{(t)}, g_{\text{pp}}^{(t)}, g_z^{(t)})$ are predicted from a sinusoidal step embedding $\mathrm{SinEmbed}(t)$ via a zero-initialized MLP, allowing low-$T$ language models ($T\in[3,5]$) to specialize early perception vs.\ late readout steps.
    \item \textbf{Pure Autonomous Mode (\texttt{autonomous=True}, Unbounded Depth Extrapolation):} $(\gamma^{(t)}, \beta^{(t)}) = (0,0)$ and $(g_{\text{pf}}, g_{\text{pp}}, g_z) = (1, 1, 0.25)$, yielding a strictly time-invariant autonomous PDE $X^{(t+1)} = \mathcal{F}(X^{(t)}, Z)$ that extrapolates seamlessly to $T \gg T_{\text{train}}$ without unseen step-embedding phases.
\end{itemize}
During training, we sample $T$ randomly (e.g., $T \in \{3,4,5\}$ for LM; $T\in[6,9]$ for reasoning), apply deep supervision on the final 2--3 steps plus a light equilibrium regularizer $\mathcal{L}_{\text{eq}} = \|X^{(T)} - X^{(T-1)}\|_2^2$, and read out logits via a tied dual projection:
\begin{equation}
\mathrm{logits} = \mathrm{RMSNorm}_Y\big(X^{(T)} W_c + Z W_d\big) E_{\text{emb}}^\top.
\end{equation}

\subsection{Exact \texorpdfstring{$O(1)$}{O(1)} Incremental Decoding}
At autoregressive decode time, each step $t \in \{0,\dots,T-1\}$ maintains only: (i) a rolling ring buffer of $(K,V)$ of size $W$ for $\Fpp$, (ii) the live operator matrix $\PhiW[t] \in \R^{H_f \times d_k \times d_v}$, and (iii) a small accumulation buffer of size $C$ that triggers an amortized Delta-Rule update every $C$ tokens. Total decode memory is strictly \textbf{$O(T(W h + H_f d_k d_v))$---independent of sequence length $N$}. Verified against full-sequence parallel forward passes, our \texttt{IncrementalPotatoDecoder} achieves exact numerical equivalence ($\max|\Delta\text{logits}| = \mathbf{2.38\times 10^{-7}}$).

\subsection{Empirically Discovered Design Laws}
Iterative falsification from v1.0 to v2.0 uncovered four general principles for dynamic-field networks:
\begin{enumerate}[leftmargin=1.5em,itemsep=1pt,topsep=2pt]
    \item \textbf{Compact Field + Wide Particle Kernel:} Allocating 10--15\% of non-embedding parameters to the field and concentrating capacity into a wide particle SwiGLU kernel beats bloated field dimensions at equal parameters and equal FLOPs.
    \item \textbf{Operator Field $\PhiW$ over Vector Slots $\Phi$:} Vector-slot mean fields ($M$ vectors) suffer severe superposition collapse on multi-query associative recall, whereas an $H_f \times d_k \times d_v$ Delta-Rule operator field solves exact recall while simultaneously improving language modeling at fewer steps ($T=4$ vs.\ $T=6$).
    \item \textbf{Random $T$ Sampling is Mandatory for $T$-Extrapolation:} Training at a fixed depth (e.g., $T=2$) causes severe divergence when evaluated at $T=8$ (TinyStories PPL spikes to $35.5$), whereas sampling $T$ randomly stabilizes trajectories across wide $T$ ranges.
    \item \textbf{Per-Stream Normalization of $[X, Z]$:} Normalizing $X$ and $Z$ separately before every concatenation prevents $X$ from drowning out $Z$ ($21.1\times$ norm mismatch observed in v1.0) and preserves entity fidelity.
\end{enumerate}

\section{Experiments}

All experiments were run on a single NVIDIA GeForce RTX 4060 (8\,GB VRAM) in PyTorch~2.9 (`bfloat16` mixed precision). Every baseline is strictly causal (`leak = 0.0`) unless explicitly noted (bidirectional Stage~1B), parameter-matched to within $0.5\%$, and evaluated on identical validation batches.

\subsection{Real-World 35M Language Modeling on FineWeb-Edu \& 1.08B Scaling}
We train a 16,384-vocab ByteLevel BPE tokenizer and evaluate three parameter-matched 35M architectures ($34.87\text{M}\text{--}34.90\text{M}$ total, $26.49\text{M}\text{--}26.51\text{M}$ non-embedding, $d_{\text{inv}}=d_{\text{model}}=512$) on the exact same $163.84\text{M}$ pretraining tokens (FineWeb-Edu + TinyStories + Q\&A prose, $N_{\text{train}}=512$, AdamW $\text{lr}=6\times 10^{-4}$, 10,000 steps). We then scale Potato-35M across two additional high-density continued-pretraining stages: Stage~2 ($+409.6\text{M}$ fresh tokens from Cosmopedia-100k + unseen FineWeb-Edu + GSM8K $\to 573.4\text{M}$ cumulative) and Stage~3 ($+507.9\text{M}$ fresh tokens from Simple \& English Wikipedia + FineMath-4+ + Orca-Math + Python-18k + unseen FineWeb-Edu $\to \mathbf{1.08\text{B}}$ cumulative), followed by aligned Chat SFT.

\begin{table}[t]
\centering
\caption{\textbf{35M Real-World FineWeb-Edu Comparison ($N_{\text{train}}=512$) and 1.08B Scaling Law.} All models are strictly causal ($\text{leak}=0.0$) and evaluated on identical held-out FineWeb-Edu validation batches from $1\times$ ($512$) to $8\times$ ($4096$) length. $\PhiW=0$ disables only Track~1 at test time.}
\label{tab:fineweb35m}
\footnotesize
\setlength{\tabcolsep}{4.5pt}
\resizebox{\textwidth}{!}{%
\begin{tabular}{lrrrrrrrr}
\toprule
\textbf{Model ($\sim$34.9M Params)} & \textbf{Tokens} & \textbf{$@512$} & \textbf{$@1024$} & \textbf{$@2048$} & \textbf{$@4096$} & \textbf{$\PhiW=0$ ($@2\text{k}$)} & \textbf{$@4\text{k}$ BW} \\
\midrule
Llama-TF 8L (Global RoPE) & 0.16B & \textbf{42.78} & 73.34 & 134.17 & 197.05 & --- & 136.9\,MB \\
SWA-TF 8L (Window $W=64$) & 0.16B & 47.39 & 44.18 & 43.88 & 45.18 & --- & 70.8\,MB \\
\textbf{Potato-35M ($T=4, \PhiW$)} & 0.16B & 45.12 & \textbf{41.59} & \textbf{40.32} & \textbf{41.87} & 56.65 ($+40.5\%$) & \textbf{70.0\,MB} \\
\midrule
Potato-35M (Stage 2 HQ) & 0.57B & 33.13 & 30.65 & 29.65 & 30.75 & 50.44 ($+70.1\%$) & 70.0\,MB \\
\textbf{Potato-35M (Stage 3, 1B)} & \textbf{1.08B} & \textbf{31.61} & \textbf{29.48} & \textbf{28.46} & \textbf{29.80} & \textbf{57.27 ($+101.2\%$!)} & \textbf{70.0\,MB} \\
\bottomrule
\end{tabular}}
\end{table}

\begin{figure}[t]
\centering
\includegraphics[width=0.96\textwidth]{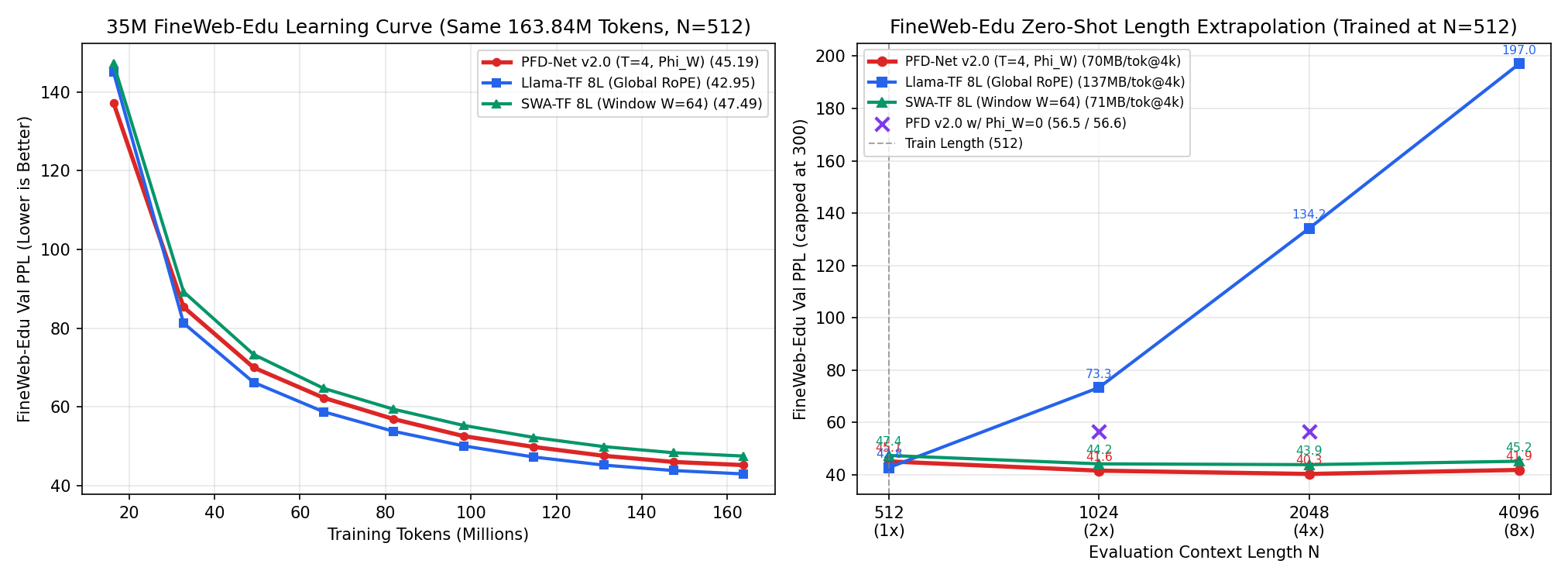}
\caption{\textbf{Same-Data 35M FineWeb-Edu Comparison ($163.84\text{M}$ tokens).} Left: validation perplexity trajectories at $N=512$. Right: zero-shot length extrapolation from $512$ ($1\times$) to $4096$ ($8\times$). Potato-35M outperforms 8-layer SWA-TF across all lengths and beats Llama-TF's best $1\times$ score across $2\times\text{--}8\times$ at half the decode bandwidth.}
\label{fig:fineweb_cmp}
\end{figure}

\begin{figure}[t]
\centering
\includegraphics[width=0.96\textwidth]{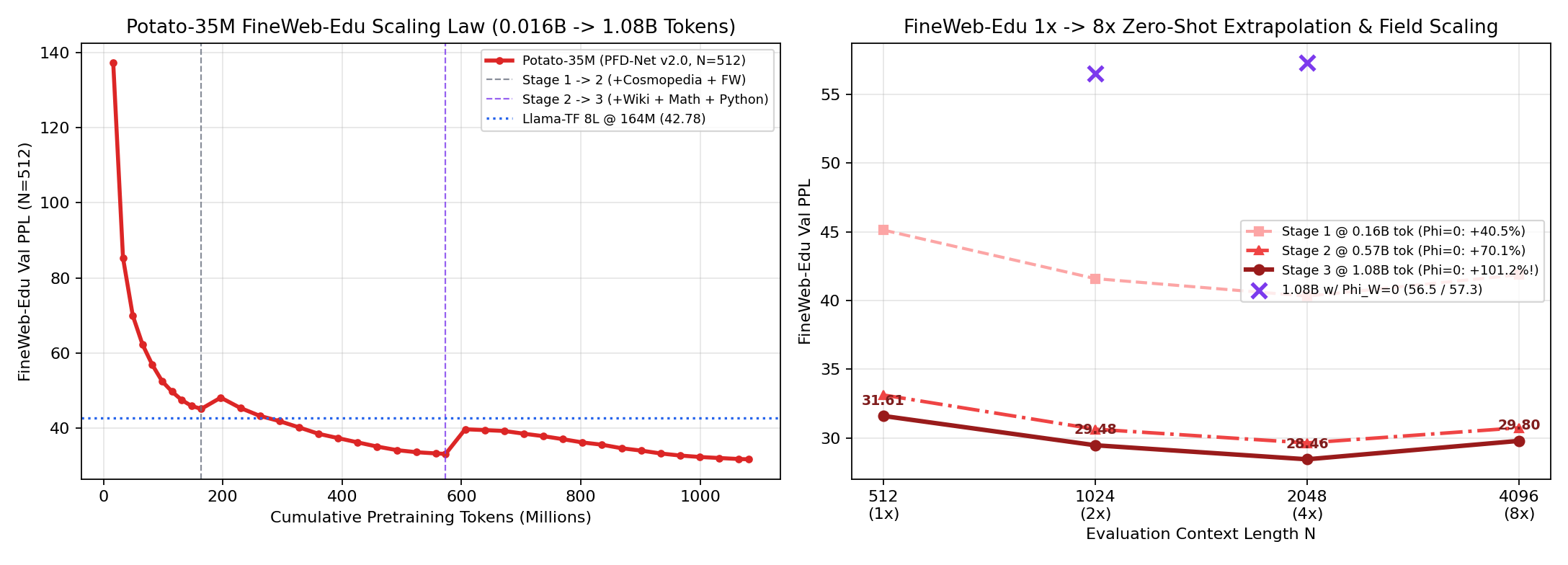}
\caption{\textbf{Potato-35M Scaling Law from $0.016\text{B}$ to $1.08\text{B}$ Tokens.} Left: FineWeb-Edu validation PPL ($N=512$) across three curriculum stages. Right: $1\times\to 8\times$ extrapolation across scale. Notably, ablating $\PhiW$ hurts $@2048$ PPL by $+40.5\%$ at $0.16\text{B}$, $+70.1\%$ at $0.57\text{B}$, and $+101.2\%$ at $1.08\text{B}$, confirming that Potato increasingly relies on its live-weight operator field as training scales.}
\label{fig:scaling1b}
\end{figure}

Table~\ref{tab:fineweb35m} and Figures~\ref{fig:fineweb_cmp}--\ref{fig:scaling1b} reveal three striking findings:
\begin{enumerate}[leftmargin=1.5em,itemsep=2pt,topsep=2pt]
    \item \textbf{Decisive Victory over Sliding-Window Attention:} Using a single shared dynamical core ($T=4$) with identical window $W=64$, Potato beats an 8-distinct-layer SWA-TF at \emph{every} length, and the advantage \emph{widens} with context: $-2.27$ ($@512$) $\to -2.59$ ($@1024$) $\to -3.56$ ($@2048$) $\to -3.31\text{ PPL}$ ($@4096$). This refutes the hypothesis that Potato's extrapolation is merely a local-window effect.
    \item \textbf{Beating Llama-TF's $1\times$ Optimum at $8\times$ Context:} Within $N=512$, 8-layer global Llama-TF holds a $2.34\text{ PPL}$ ($0.053\text{ nats}$) advantage and trains $3.25\times$ faster in eager PyTorch (discussed candidly in Section~\ref{sec:limitations}). Beyond $N=512$, however, Llama-TF collapses ($73.3 \to 134.2 \to 197.1$), while Potato improves monotonically to $41.59$ ($2\times$), $40.32$ ($4\times$), and $41.87$ ($8\times$)---all better than Llama-TF's best $1\times$ score ($42.78$)---at half the memory bandwidth.
    \item \textbf{Super-Scaling Utilization of $\PhiW$:} Scaling Potato-35M from $0.16\text{B}$ to $1.08\text{B}$ tokens drives all OOD lengths ($1024, 2048, 4096$) below $30\text{ PPL}$ ($29.48 / 28.46 / 29.80$). Remarkably, zeroing $\PhiW$ incurs an increasingly massive penalty as the model improves: $+40.5\%$ ($0.16\text{B}$) $\to +70.1\%$ ($0.57\text{B}$) $\to \mathbf{+101.2\%}$ ($1.08\text{B}$, doubling perplexity from $28.46$ to $57.27$). In live interactive chat (\texttt{chat\_pfd.py}), Potato-35M streams at \textbf{$94.1\text{ tok/s}$} using only \textbf{$85\text{ MB}$} of VRAM (Stage~2 aligned SFT PPL $6.58$).
\end{enumerate}

\subsection{TinyStories 15.7M Four-Family Benchmark}
To include a Gated Linear Attention (GLA / Mamba-2 SSD) baseline alongside Llama-TF and SWA-TF at equal parameters ($\sim 15.7\text{M}$ total, $\sim 14.15\text{M}$ non-embedding), we train all four families on TinyStories~\cite{eldan2023tinystories} ($13.11\text{M}$ tokens, BPE-4096, $N_{\text{train}}=256$). Table~\ref{tab:tinystories} shows that Potato v2.0 ($T=4$) ranks \textbf{\#1 at every context length} ($256, 512, 1024$) with the lowest decode bandwidth ($31.5\text{ MB/tok}$), while requiring $37\%$ less training time than the earlier vector-slot Potato v1.3 ($T=6$) and exhibiting $6.4\times$ higher field utilization ($\Phi=0$ delta $+1.15$ vs.\ $+0.18$).

\begin{table}[t]
\centering
\caption{\textbf{TinyStories 15.7M Four-Family Benchmark ($13.11\text{M}$ tokens, $N_{\text{train}}=256$).} Potato v2.0 achieves the lowest perplexity across all lengths with only $T=4$ steps and minimal $@4\text{k}$ decode bandwidth.}
\label{tab:tinystories}
\footnotesize
\setlength{\tabcolsep}{4.5pt}
\resizebox{\textwidth}{!}{%
\begin{tabular}{lrrrrrrr}
\toprule
\textbf{Model ($\sim$15.7M, $\text{leak}=0.0$)} & \textbf{Params} & \textbf{PPL$@256$} & \textbf{PPL$@512$} & \textbf{PPL$@1024$} & \textbf{$\Phi=0$ ($@1\text{k}$)} & \textbf{$@4\text{k}$ BW} & \textbf{Time} \\
\midrule
Llama-TF 8L (Global RoPE) & 15.74M & 8.21 & 8.81 & 12.10 & --- & 81.8\,MB & 152\,s \\
SWA-TF 8L (Window $W=64$) & 15.74M & 8.06 & 7.79 & 7.98 & --- & 32.3\,MB & 149\,s \\
GLA 8L ($O(1)$ Linear Attn) & 15.73M & 8.48 & 8.20 & 8.32 & --- & 31.8\,MB & 286\,s \\
Potato v1.3 ($T=6$, Vector $\Phi$) & 15.71M & 7.97 & 7.71 & 7.91 & 7.89 ($+0.18$) & \textbf{31.5\,MB} & 909\,s \\
\textbf{Potato v2.0 ($T=4$, Operator $\PhiW$)} & \textbf{15.70M} & \textbf{7.90} & \textbf{7.59} & \textbf{7.75} & \textbf{8.90 ($+1.15$)} & \textbf{31.5\,MB} & 571\,s \\
\bottomrule
\end{tabular}}
\end{table}

\subsection{Exact Associative Recall: Zoology MQAR}
Vector-slot mean fields can suffer capacity collapse on dense random key-value recall. We test this directly on Zoology Multi-Query Associative Recall (MQAR)~\cite{arora2024zoology} ($N=120$, $V=128$, $K\in\{4,8,12,16\}$ KV pairs) constructed so every query distance is $\ge 57$, strictly exceeding the maximum 4-step local receptive field ($4\times 11 = 44$). Thus, local attention alone is mathematically blind to the answer.

\begin{table}[t]
\centering
\caption{\textbf{Zoology MQAR Exact Associative Recall ($\text{gap}\ge 57 > \text{RF } 44$, $\sim 0.9\text{M}$ non-emb params).} Upgrading from vector slots to Potato's live-weight Gated Delta-Rule operator field $\PhiW$ boosts $K=16$ recall from $10.3\%$ to \textbf{$93.7\%$}, surpassing GLA by $+81.4$ percentage points.}
\label{tab:mqar}
\footnotesize
\setlength{\tabcolsep}{4.5pt}
\resizebox{\textwidth}{!}{%
\begin{tabular}{lrrrrrr}
\toprule
\textbf{Model ($\text{leak}=0.0$)} & \textbf{Non-Emb} & \textbf{$K=4$} & \textbf{$K=8$} & \textbf{$K=12$} & \textbf{$K=16$} & \textbf{$\Phi=0$ ($K=4$)} \\
\midrule
Global TF 4L (Upper Bound, $O(N^2)$) & 902K & 99.90\% & 99.90\% & 100.00\% & 99.93\% & --- \\
SWA-TF 4L ($W=12$, Local Lower Bound) & 902K & 2.83\% & 3.64\% & 2.90\% & 3.32\% & --- \\
GLA 4L ($O(1)$ Linear Attention) & 879K & 36.96\% & 21.09\% & 15.72\% & 12.23\% & --- \\
Potato v1.3 Vector-Slot Field ($M=16$) & 1,106K & 25.73\% & 15.14\% & 12.17\% & 10.33\% & 3.22\% \\
\textbf{Potato v2.0 Operator Field ($4\times 48\times 48$)} & \textbf{895K} & \textbf{97.51\%} & \textbf{96.44\%} & \textbf{94.97\%} & \textbf{93.66\%} & \textbf{2.98\% ($-94.5\%$)} \\
\bottomrule
\end{tabular}}
\end{table}

\begin{figure}[t]
\centering
\includegraphics[width=0.92\textwidth]{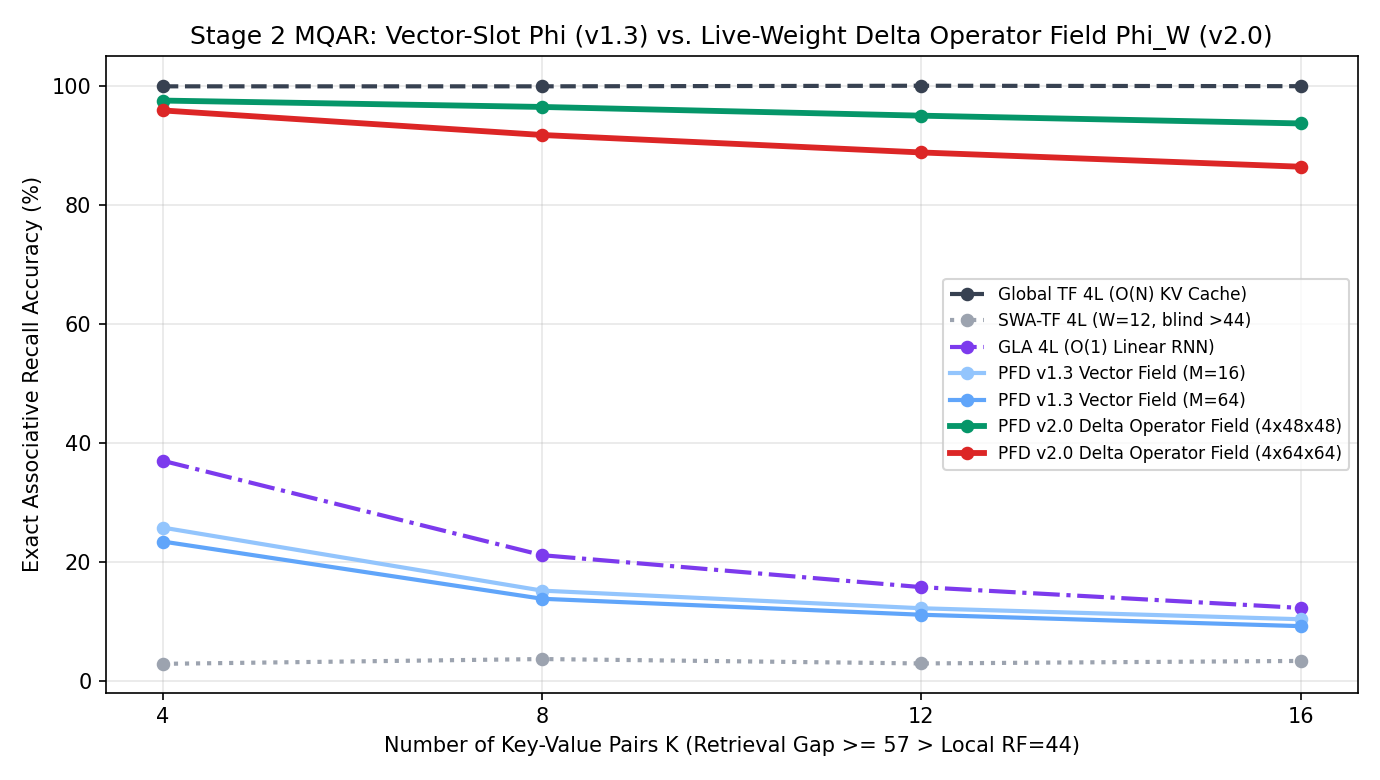}
\caption{\textbf{Zoology MQAR Capacity Curve.} Potato v2.0's live-weight Delta-Rule operator field $\PhiW$ closes almost the entire gap to quadratic Global Attention while retaining $O(1)$ decode memory; ablating $\PhiW$ drops accuracy by $-94.5$ percentage points to the local lower bound ($2.98\%$).}
\label{fig:mqar}
\end{figure}

As shown in Table~\ref{tab:mqar} and Figure~\ref{fig:mqar}, pure local SWA-TF sits at chance ($2.8\%\text{--}3.6\%$), additive GLA degrades sharply under interference ($37.0\% \to 12.2\%$), and vector-slot $\Phi$ saturates ($25.7\% \to 10.3\%$). Potato v2.0's live-weight Delta-Rule operator field $\PhiW$ achieves \textbf{$97.51\% \to 93.66\%$} across $K=4\to 16$ with fewer parameters ($895\text{K}$), and disabling $\PhiW$ crashes accuracy to $2.98\%$ ($-94.5\%$).

\subsection{Zero-CoT Latent Thinking Depth Extrapolation (iGSM Math)}
A critical question distinguishes Potato from stacked Gated DeltaNet or GLA models: \emph{given the same $O(1)$ decode memory, what unique capability does a shared autonomous dynamical core provide?} We answer this using a natural-language iGSM-style~\cite{allenzhu2024physics} grade-school math word-problem benchmark modulo 7 containing non-linear conditional branches (\emph{``David has Kate doubled if under 4 else plus 6''}) and two-variable DAG sums (\emph{``Alice has Maya plus Carol''}) so algebraic shortcutting is impossible.

Crucially, \textbf{zero Chain-of-Thought tokens} are allowed in the prompt or output; models read only the English problem and predict the single final digit after \texttt{Answer:}. All four equal-parameter ($\sim 1.91\text{M}$) families train for 6,000 steps exclusively on shallow reasoning depths $\text{op}\in[1..5]$ under an identical dense latent supervision protocol, and are evaluated strictly on final-answer accuracy up to $\text{op}=13$ ($2.6\times$ depth).

\begin{table}[t]
\centering
\caption{\textbf{Zero-CoT Natural-Language iGSM Latent Thinking Depth Extrapolation ($\sim 1.91\text{M}$ params, trained on $\text{op}\le 5$, random chance $14.3\%$).} Top: four-family comparison. Bottom: test-time compute scaling of the \emph{exact same} autonomous Potato checkpoint across latent steps $T=6\to 20$, exposing a crisp causal wavefront.}
\label{tab:igsm}
\footnotesize
\setlength{\tabcolsep}{4.5pt}
\resizebox{\textwidth}{!}{%
\begin{tabular}{lrrrrrrr}
\toprule
\textbf{Model / Test-Time $T$ (0 CoT)} & \textbf{$\text{op}=1$} & \textbf{$\text{op}=3$} & \textbf{$\text{op}=5$ ($1\times$)} & \textbf{$\text{op}=7^\star$} & \textbf{$\text{op}=9^\star$} & \textbf{$\text{op}=11^\star$} & \textbf{$\text{op}=13^\star$} \\
\midrule
Llama-TF 6L (Global RoPE) & 100.0\% & 90.6\% & 69.8\% & 27.1\% & 17.7\% & 22.1\% & 20.6\% \\
SWA-TF 6L (Window $W=32$) & 100.0\% & 90.9\% & 64.6\% & 20.3\% & 20.8\% & 17.2\% & 18.0\% \\
GLA 6L ($O(1)$ Linear Attn) & 100.0\% & 90.1\% & 65.4\% & 24.0\% & 22.1\% & 17.7\% & 19.3\% \\
\textbf{Potato (Autonomous, Best $T$)} & \textbf{100.0\%} & \textbf{92.7\%} & \textbf{72.1\%} & \textbf{57.0\%} & \textbf{41.7\%} & \textbf{28.6\%} & \textbf{22.4\%} \\
\midrule
\quad Potato @ $T=6$ (same depth as 6L) & 100.0\% & 90.6\% & 71.6\% & 26.3\% & 24.5\% & 19.3\% & 20.1\% \\
\quad Potato @ $T=8$ ($+2$ latent steps) & 100.0\% & 90.6\% & \textbf{72.1\%} & \textbf{56.2\%} & 28.1\% & 18.2\% & 19.8\% \\
\quad Potato @ $T=12$ ($+6$ latent steps) & 100.0\% & 91.4\% & 71.9\% & \textbf{57.0\%} & \textbf{41.7\%} & 26.6\% & 20.3\% \\
\quad Potato @ $T=20$ ($+14$ latent steps) & 100.0\% & \textbf{92.7\%} & 69.5\% & 55.2\% & 40.4\% & \textbf{28.6\%} & \textbf{22.4\%} \\
\bottomrule
\end{tabular}}
\end{table}

\begin{figure}[t]
\centering
\includegraphics[width=0.96\textwidth]{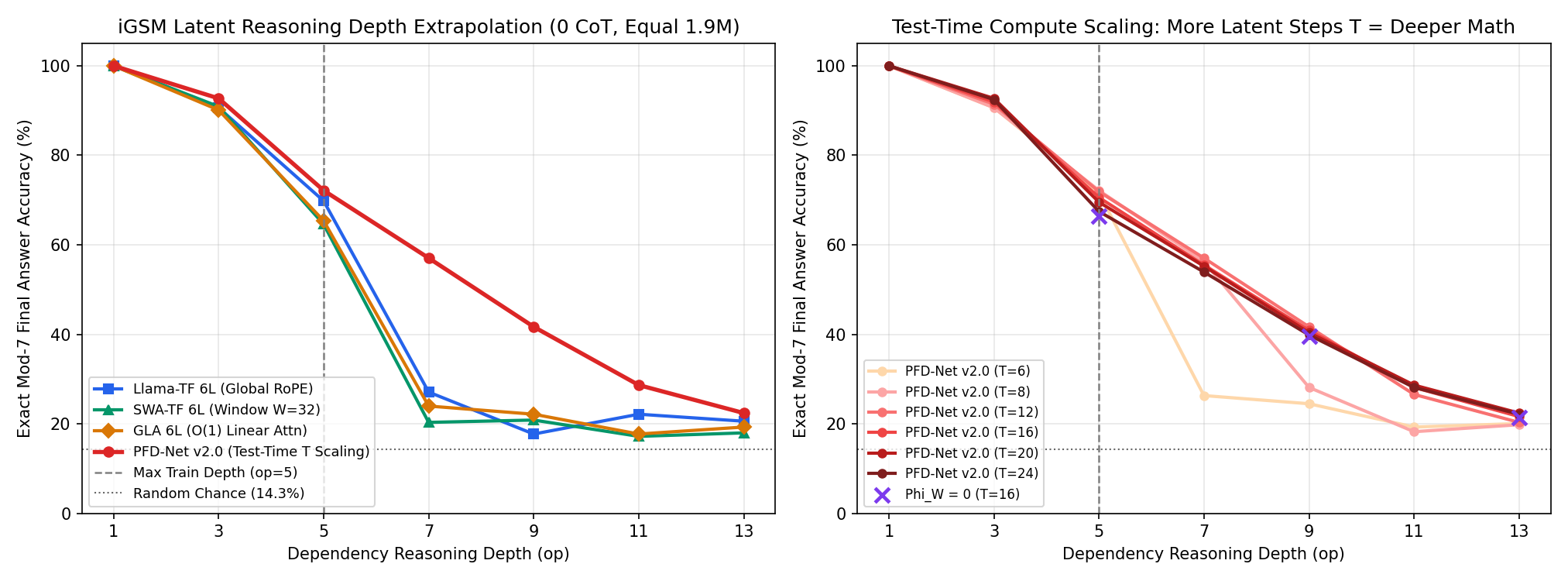}
\caption{\textbf{Zero-CoT iGSM Depth Extrapolation and Latent Wavefront.} Left: all three fixed 6-layer families hit a hard depth wall at $\text{op}=7$, whereas Potato leads at every depth. Right: holding weights fixed, stepping $T=6\to 8$ unlocks $\text{op}=7$ ($26.3\%\to 56.2\%$), and stepping $T=8\to 12$ unlocks $\text{op}=9$ ($28.1\%\to 41.7\%$).}
\label{fig:igsm}
\end{figure}

Table~\ref{tab:igsm} and Figure~\ref{fig:igsm} expose a textbook \textbf{causal reasoning wavefront}: at $T=6$, Potato hits the exact same 6-layer wall as Llama-TF, SWA-TF, and GLA ($\text{op}=7$: $26.3\%$ vs.\ $20.3\%\text{--}27.1\%$). Increasing $T$ from $6\to 8$ with zero parameter or prompt changes instantaneously lifts $\text{op}=7$ by \textbf{$+29.9\%$} ($26.3\%\to 56.2\%$); increasing $T$ from $8\to 12$ lifts $\text{op}=9$ by \textbf{$+13.6\%$} ($28.1\%\to 41.7\%$); and $T=20$ pushes $\text{op}=11$ to $28.6\%$. Furthermore, Potato exhibits superior sample efficiency: by step 2,000 it reaches $59.9\%$ on $\text{op}=5$ vs.\ $26.0\%\text{--}33.3\%$ for the three 6-layer baselines.

\subsection{Real-Hardware GPU Decode Throughput \& VRAM (RTX 4060)}
\begin{figure}[t]
\centering
\includegraphics[width=0.96\textwidth]{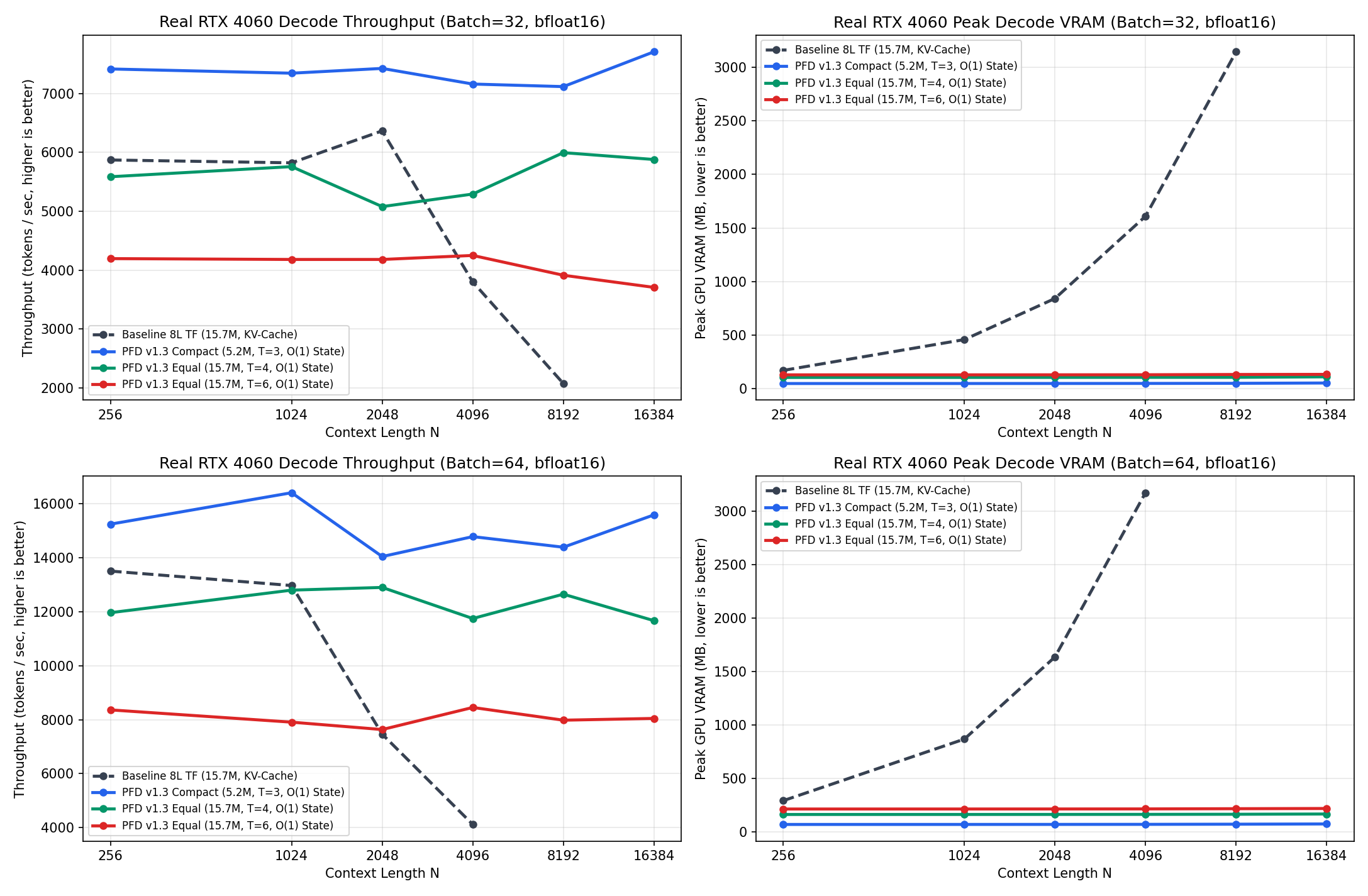}
\caption{\textbf{Real-Hardware RTX 4060 Decode Benchmark ($N=256\to 16{,}384$).} KV-Cache Transformer latency and VRAM grow linearly until OOM; Potato remains completely flat, achieving $2.9\times$ speedup and $30.5\times$ VRAM reduction at $B=32, N=8192$ ($1.73\times$ speedup already at $B=64, N=2048$).}
\label{fig:decode}
\end{figure}

To move beyond theoretical FLOPs/byte estimates, we benchmark real incremental decoding (verified equivalent to full forward within $5.96\times 10^{-7}$) on an RTX 4060 (8\,GB) from $N=256$ to $N=16{,}384$ for 15.7M parameter models at batch sizes $B=32$ and $B=64$ (Table~\ref{tab:decode}, Figure~\ref{fig:decode}).

\begin{table}[t]
\centering
\caption{\textbf{Real RTX 4060 (8\,GB) Incremental Decode Latency (TPOT), Throughput, and Peak VRAM (15.7M models).} Potato maintains flat latency and constant VRAM out to $N=16{,}384$, where KV-Cache Transformer runs out of memory.}
\label{tab:decode}
\footnotesize
\setlength{\tabcolsep}{4.5pt}
\resizebox{\textwidth}{!}{%
\begin{tabular}{llrrrr}
\toprule
\textbf{Batch} & \textbf{Model} & \textbf{$N=2048$} & \textbf{$N=4096$} & \textbf{$N=8192$} & \textbf{$N=16384$} \\
\midrule
\multirow{3}{*}{$B=32$} & KV-Cache TF 8L & 5.03\,ms / 840\,MB & 8.42\,ms / 1,609\,MB & 15.41\,ms / 3,147\,MB & \textbf{OOM} \\
 & \textbf{Potato Equal ($T=4$)} & 6.30\,ms / 102\,MB & \textbf{6.05\,ms / 103\,MB} & \textbf{5.34\,ms / 103\,MB} & \textbf{5.44\,ms / 108\,MB} \\
 & Potato Compact ($T=3$) & \textbf{4.31\,ms / 45\,MB} & \textbf{4.47\,ms / 46\,MB} & \textbf{4.50\,ms / 47\,MB} & \textbf{4.15\,ms / 50\,MB} \\
\midrule
\multirow{2}{*}{$B=64$} & KV-Cache TF 8L & 8.58\,ms / 1,637\,MB & 15.55\,ms / 3,173\,MB & \textbf{OOM} & \textbf{OOM} \\
 & \textbf{Potato Equal ($T=4$)} & \textbf{4.96\,ms / 164\,MB} & \textbf{5.45\,ms / 164\,MB} & \textbf{5.06\,ms / 165\,MB} & \textbf{5.48\,ms / 168\,MB} \\
\bottomrule
\end{tabular}}
\end{table}

At $B=32, N=8192$, equal-parameter Potato ($T=4$) achieves a \textbf{$2.9\times$ wall-clock speedup} ($5.34\text{ ms}$ vs.\ $15.41\text{ ms}$) and \textbf{$30.5\times$ lower VRAM} ($103\text{ MB}$ vs.\ $3{,}147\text{ MB}$). At $B=64$, Potato already overtakes the KV-cache Transformer by \textbf{$1.73\times$} at $N=2048$ and runs effortlessly at $N=16{,}384$ in $168\text{ MB}$ where Transformers OOM at $N=8192$.

\subsection{Algorithmic Algebra, Global Reversals, and Non-Language 2D Spatial Planning}
\begin{figure}[t]
\centering
\includegraphics[width=0.92\textwidth]{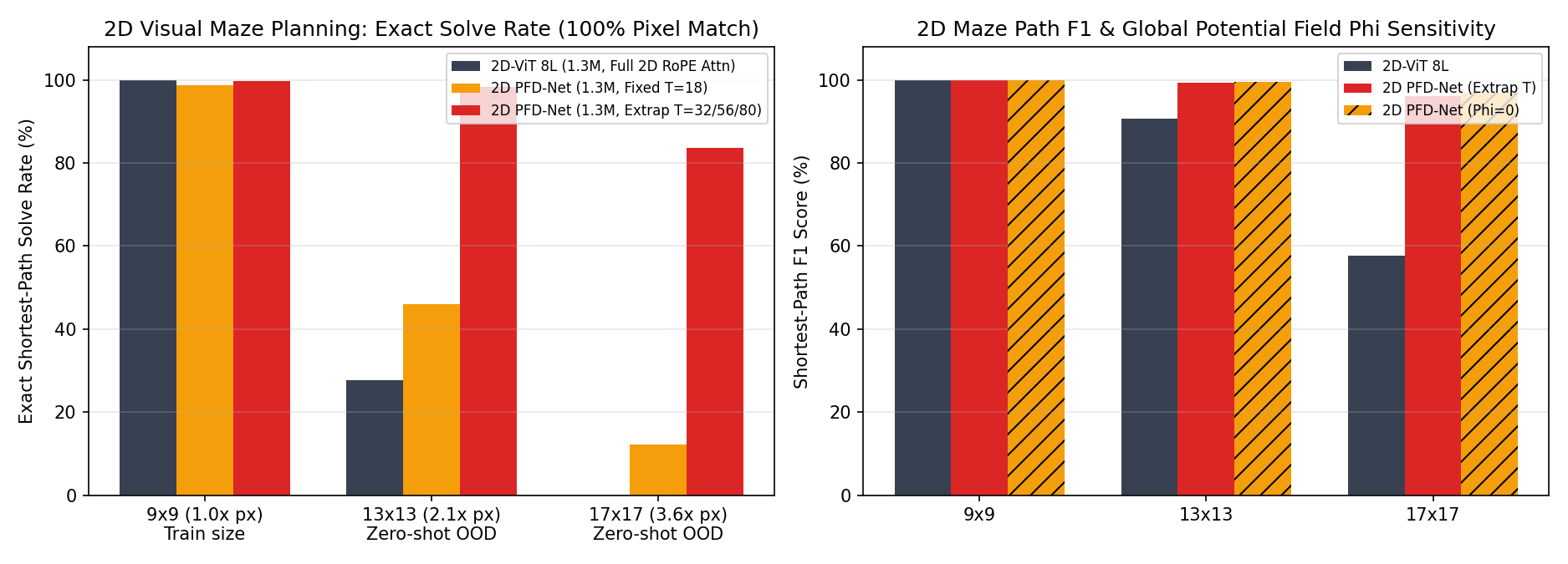}
\caption{\textbf{Non-Language Validation: 2D Visual Maze Shortest-Path Planning.} Trained exclusively on $9\times 9$ grids, 2D Potato generalizes to $13\times 13$ ($98.2\%$) and $17\times 17$ ($89.5\%$ peak at $T=48$), while an equal-parameter 8-layer 2D-ViT collapses to $0.0\%$ exact solve rate on $17\times 17$.}
\label{fig:maze}
\end{figure}

\begin{figure}[t]
\centering
\includegraphics[width=0.92\textwidth]{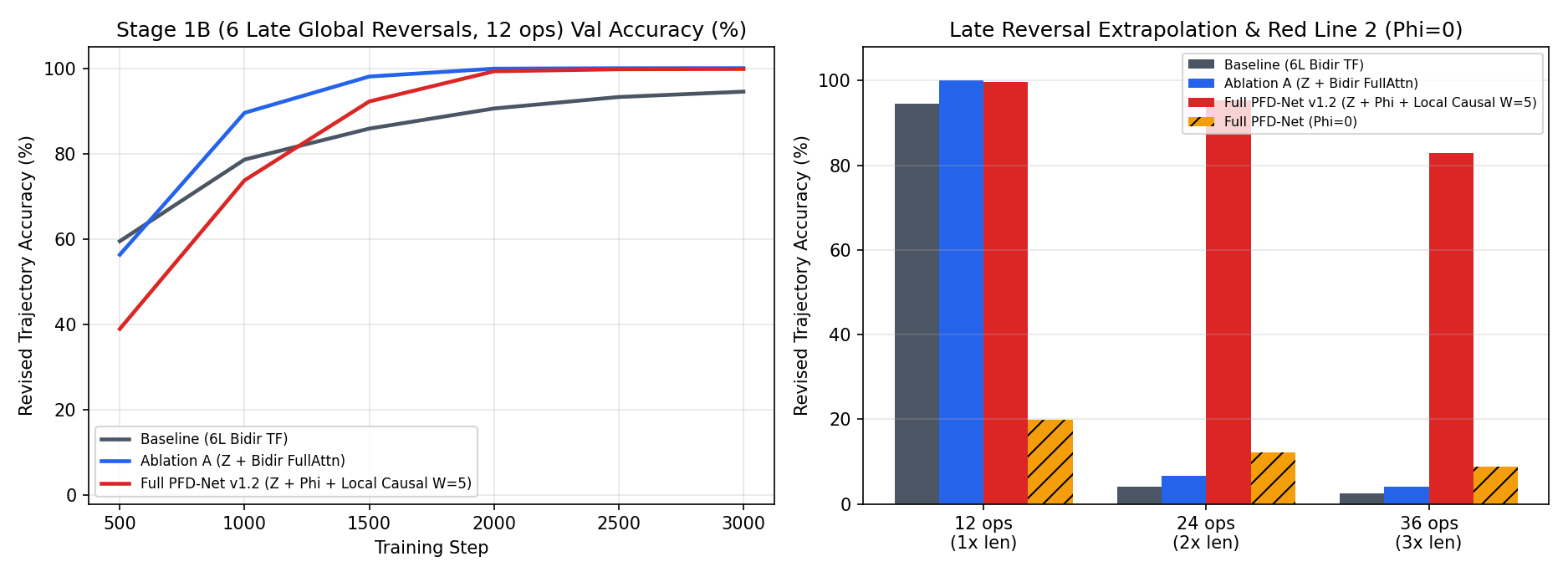}
\caption{\textbf{Stage 1B Global Reversal (6 Late Retroactive Rules).} Potato sustains $95.4\%$ ($2\times$) and $82.9\%$ ($3\times$) trajectory accuracy while full bidirectional Transformers collapse below $7\%$; zeroing $\Phi$ drops Potato by $-79.9$ percentage points.}
\label{fig:reversal}
\end{figure}

Because Potato models general interacting particle dynamics rather than language-specific heuristics, we validate cross-domain generality across three non-LM benchmarks (Table~\ref{tab:crossdomain}, Figures~\ref{fig:maze}--\ref{fig:reversal}):
\begin{itemize}[leftmargin=1.5em,itemsep=2pt,topsep=2pt]
    \item \textbf{Non-Solvable Group Composition ($A_5$ and Full $S_5$, $NC^1$-Complete~\cite{liu2023transformers}):} Trained on length $12$, Potato achieves \textbf{$97.00\%$} exact trajectory accuracy at $4\times$ length ($L=48$) on $A_5$ vs.\ $9.99\%$ for Baseline TF and $30.49\%$ for Looped TF. On full 120-element $S_5$, providing frozen $5\times 5$ permutation-matrix invariants $Z$ unlocks \textbf{$97.33\%$} $4\times$ accuracy in 39 seconds vs.\ $15.87\%$ for Transformer with the exact same structured $Z$, highlighting the importance of the background invariant landscape.
    \item \textbf{Stage 1B Late Global Reversals:} A multi-variable state-tracking task appended with 6 global retroactive reversal operators at the sequence tail. Potato reaches \textbf{$99.79\% / 95.40\% / 82.86\%$} across $1\times / 2\times / 3\times$ length vs.\ $94.51\% / 4.10\% / 2.41\%$ for Bidirectional TF and $100\% / 6.71\% / 4.08\%$ for Bidirectional Looped TF; zeroing $\Phi$ collapses Potato by \textbf{$-79.91\%$}.
    \item \textbf{2D Visual Maze Planning ($9\times 9 \to 17\times 17$):} Replacing 1D windows with a 2D $3\times 3$ local interaction kernel plus global field $\Phi$, 2D Potato trained solely on $9\times 9$ mazes solves \textbf{$98.24\%$} of $13\times 13$ mazes and \textbf{$89.45\%$} of $17\times 17$ mazes (peak at $T=48$, $83.59\%$ at $T=80$) via an emergent dead-end-pruning relaxation wave, whereas an equal-parameter 8-layer 2D-ViT drops from $100\%$ to $27.73\%$ ($13\times 13$) and \textbf{$0.00\%$} ($17\times 17$).
\end{itemize}

\begin{table}[t]
\centering
\caption{\textbf{Algorithmic \& Cross-Domain Generality ($\sim 1.32\text{M}$ equal non-emb params).} Potato's particle-field dynamics transfer directly to non-solvable algebra, global retroactive logic, and 2D spatial path planning.}
\label{tab:crossdomain}
\footnotesize
\setlength{\tabcolsep}{4.5pt}
\resizebox{\textwidth}{!}{%
\begin{tabular}{llrrr}
\toprule
\textbf{Domain / Benchmark} & \textbf{Model ($\sim 1.32\text{M}$)} & \textbf{$1\times$ Train Scale} & \textbf{$2\times$ OOD} & \textbf{$3\times\text{--}4\times$ OOD} \\
\midrule
\multirow{3}{*}{$A_5$ Group ($L=12\to 48$)} & Baseline TF 6L & 35.44\% & 18.52\% & 9.99\% ($4\times$) \\
 & Looped TF (Ablation A) & 98.49\% & 60.07\% & 30.49\% ($4\times$) \\
 & \textbf{Potato (Full)} & \textbf{98.57\%} & \textbf{98.78\%} & \textbf{97.00\% ($4\times$)} \\
\midrule
\multirow{2}{*}{Full $S_5$ w/ Struct $Z$ ($12\to 48$)} & Baseline TF + Struct $Z$ & 61.74\% & 31.61\% & 15.87\% ($4\times$) \\
 & \textbf{Potato + Struct $Z$} & \textbf{99.51\%} & \textbf{99.92\%} & \textbf{97.33\% ($4\times$)} \\
\midrule
\multirow{3}{*}{Stage 1B Global Reversal ($12\to 36$)} & Bidir TF 6L ($O(N^2)$) & 94.51\% & 4.10\% & 2.41\% ($3\times$) \\
 & Bidir Looped TF & \textbf{100.00\%} & 6.71\% & 4.08\% ($3\times$) \\
 & \textbf{Potato ($\Phi=0$: $-79.9\%$)} & 99.79\% & \textbf{95.40\%} & \textbf{82.86\% ($3\times$)} \\
\midrule
\multirow{2}{*}{2D Visual Maze ($9^2\to 17^2$)} & 8L 2D-ViT & \textbf{100.00\%} & 27.73\% ($13^2$) & 0.00\% ($17^2$) \\
 & \textbf{2D Potato ($T=32/36/48$)} & 99.80\% & \textbf{98.24\%} ($13^2$) & \textbf{89.45\%} ($17^2$) \\
\bottomrule
\end{tabular}}
\end{table}

\section{Related Work}

\textbf{Linear Attention, Delta-Rule Fast Weights, and State-Space Models.}
Linear attention and SSMs replace quadratic attention with recurrent matrix states~\cite{katharopoulos2020transformers,gu2024mamba2,yang2024gla}. Fast Weight Programmers~\cite{schlag2021linear} and Gated DeltaNet~\cite{yang2025gateddeltanet} showed that adding a Delta-Rule error-correction term overcomes the memory collision of additive linear attention. Titans~\cite{behrouz2024titans} further pair short-term attention windows with test-time updated neural long-term memories. Potato shares the hybrid local-window + Delta-Rule fast-weight philosophy, but embeds it inside a \emph{P3M particle-field dynamical system} with a constant invariant $Z$ and a \emph{shared recurrent dynamical core}, unlocking test-time latent depth scaling that stacked linear models lack.

\textbf{Recurrent Depth and Latent Reasoning.}
Universal Transformers~\cite{dehghani2019universal} and recent Recurrent Depth / Huginn models~\cite{geiping2025recurrent} loop shared Transformer layers to scale test-time compute in latent space without emitting CoT tokens. However, looping full softmax attention retains $O(N^2)$ prefill, $O(N)$ KV-cache explosion, and poor length extrapolation (as confirmed by our Ablation~A Looped-TF baselines in $A_5$ and Stage~1B). Potato resolves this bottleneck by replacing the global attention track inside the recurrent core with an $O(1)$ live-weight operator field $\PhiW$ plus translation-invariant $\Fpp$.

\section{Known Limitations and Open Roadmap}
\label{sec:limitations}

Because our goal is open scientific progress rather than hiding trade-offs, we explicitly document the three main limitations observed on our single-GPU setup and invite community contributions:

\begin{enumerate}[leftmargin=1.5em,itemsep=3pt,topsep=2pt]
    \item \textbf{Pure PyTorch Chunk-Wise Delta-Rule Overhead:} Our reference implementation of the operator field module (\texttt{Gated\-Delta\-Operator\-Field}) executes the chunk recurrence in pure Eager PyTorch, incurring substantial kernel-launch overhead compared to FlashAttention. Implementing a fused chunk-parallel \textbf{Triton / CUDA kernel} (in the spirit of \texttt{flash-linear-attention}) should yield dramatic training speedups.
    \item \textbf{Dense $16\times$ FFN Training Cost ($3.25\times$ Wall-Clock vs.\ Llama-TF):} Concentrating non-embedding capacity into a single $16\times$-wide dense SwiGLU kernel (\texttt{mlp\_x\_dim=10240}) iterated $T=4$ times makes training $3.25\times$ slower in wall-clock time than an 8-layer Llama-TF at equal parameters, and leaves a $2.34\text{ PPL}$ gap inside $N=512$. Replacing the dense $16\times$ FFN with a \textbf{fine-grained sparse Mixture-of-Experts (MoE) dynamical core} is a particularly promising path to match Iso-FLOPs training speed while preserving or expanding parameter capacity.
    \item \textbf{Single-8GB-GPU Scale Ceiling:} All results here reach up to $35\text{M}$ parameters and $1.08\text{B}$ tokens. Evaluating Potato at $125\text{M}$, $350\text{M}$, and $1\text{B}+$ parameters on multi-GPU clusters across standard zero-shot suites (\texttt{LAMBADA}, \texttt{HellaSwag}, \texttt{ARC}, \texttt{PIQA}, \texttt{RULER}, \texttt{BABILong}) remains essential future work.
\end{enumerate}

\section{Conclusion}

By reinterpreting token interaction through the lens of a many-body Particle-Field dynamical system, \textbf{Potato} unifies $O(1)$ constant-memory decoding, $8\times$ zero-shot length extrapolation, high-density associative recall, and zero-CoT latent thinking depth extrapolation inside a single architecture. Even on a single 8\,GB consumer RTX 4060, Potato demonstrates consistent advantages over equal-parameter Transformers, Sliding-Window Transformers, and Gated Linear Attention across real-world English modeling (scaling smoothly to $1.08\text{B}$ tokens with $+101.2\%$ field reliance), MQAR, iGSM math reasoning, group algebra, and 2D spatial planning. We release the complete codebase, reproducible scripts, and pretrained checkpoints under MITNC-1.0 so the broader community can write fused kernels, test sparse MoE dynamical cores, and push Potato to frontier scale.

\section*{Acknowledgments}
This project was conceived, implemented, debugged, and empirically validated through a close human--AI collaboration between the author and an AI research assistant (Gemini / Antigravity) running on a single consumer 8\,GB NVIDIA RTX 4060 GPU.

\end{document}